\documentclass[sigconf]{acmart}

\usepackage{microtype}
\usepackage{booktabs}
\usepackage{graphicx}
\usepackage{balance}

\copyrightyear{2026}
\acmYear{2026}
\setcopyright{cc}
\setcctype{by}
\acmConference[FSE Companion '26]{34th ACM Joint European Software Engineering Conference and Symposium on the Foundations of Software Engineering}{July 05--09, 2026}{Montreal, QC, Canada}
\acmBooktitle{34th ACM Joint European Software Engineering Conference and Symposium on the Foundations of Software Engineering (FSE Companion '26), July 05--09, 2026, Montreal, QC, Canada}
\acmDOI{10.1145/3803437.3807386}
\acmISBN{979-8-4007-2636-1/2026/07}

\begin{document}

\title{Inspectable Control for Structure-Preserving Software Regeneration}

\author{Alexey Gavrilov}
\affiliation{\institution{ITMO University}\city{Saint-Petersburg}\country{Russia}}
\email{alexgavrilov28@gmail.com}

\author{Alan-Barsag Gazzaev}
\affiliation{\institution{ITMO University}\city{Saint-Petersburg}\country{Russia}}
\email{alanrbtx@gmail.com}

\author{Mikhail Mozikov}
\affiliation{\institution{AXXX}\city{Moscow}\country{Russia}}
\email{mozikov@axxx.tech}

\author{Ilya Makarov}
\affiliation{\institution{AXXX}\city{Moscow}\country{Russia}}
\email{iamakarov@itmo.ru}

\author{Sergey Muravyov}
\affiliation{\institution{ITMO University}\city{Saint-Petersburg}\country{Russia}}
\email{mursmail@gmail.com}

\begin{abstract}
Software-engineering workflows such as constrained repair, staged refinement, and structure-preserving modification require control over what changes and what remains fixed. Token-level generation is a weak control surface for these operations because it constrains local surface text rather than the coarse structural invariants that software engineering often aims to preserve. We study hierarchical discrete latents as an inspectable intermediate representation for software artifacts: a hierarchical VQ-VAE compresses a 64-token Python function into coarse and fine discrete codes, and masked discrete generation regenerates only selected positions under partial constraints. On 2,000 preprocessed Python functions, locking four top-level codes improves parse rate from 0.453 to 0.591 while preserving substantial change in unlocked positions (edit freedom, 0.936) and near-maximal sample uniqueness (diversity, 0.998). Under fixed coarse context, lower-level refinement is weaker but remains monotonic, supporting a coarse-to-fine reading of the hierarchy. Overall, these results provide early evidence for a practical control layer that supports bounded, structure-preserving software-artifact regeneration above the token level.
\end{abstract}

\ccsdesc[500]{Software and its engineering~Automatic programming}
\ccsdesc[500]{Software and its engineering~Software maintenance tools}
\keywords{controllable code generation, structure-preserving code regeneration, hierarchical discrete latent representations, latent-space control, masked discrete generation, discrete diffusion, code editing, software engineering}

\maketitle

\section{Problem Setting and Method}
Many software-engineering tasks are better described as \emph{controlled modification} than as free-form generation: a developer wants to preserve a high-level plan, regenerate only a bounded region, and inspect where change propagates~\cite{barke2023groundedcopilot,zhang2023repocoder}. Surface-token interfaces make that awkward because the directly manipulable object is text.

We therefore study hierarchical discrete latents as an \emph{inspectable control layer} for software artifacts. Our system combines a hierarchical VQ-VAE with masked discrete regeneration~\cite{razavi2019vqvae2,austin2021d3pm,sahoo2024simple}. Each 64-token Python function is encoded into 16 top-level codes and 32 lower-level codes. Control is exposed through \emph{lock-and-regenerate}: selected latent positions are frozen, the rest are regenerated, and the decoder reconstructs the final function. Developers therefore do not edit embeddings directly; they choose which latent positions remain fixed. We intentionally study a narrow setting---short Python functions, argmax decoding, and structural proxies---to isolate controllability before broader evaluations.

\paragraph{Contributions.} (1) We introduce an inspectable hierarchical latent control layer for code. (2) We show that freezing coarse latent structure improves parse rate while preserving substantial freedom in editable regions. (3) We demonstrate a controllability--freedom trade-off that enables bounded, structure-preserving regeneration above the token level.

\begin{figure}[t]
  \centering
  \includegraphics[width=0.87\columnwidth]{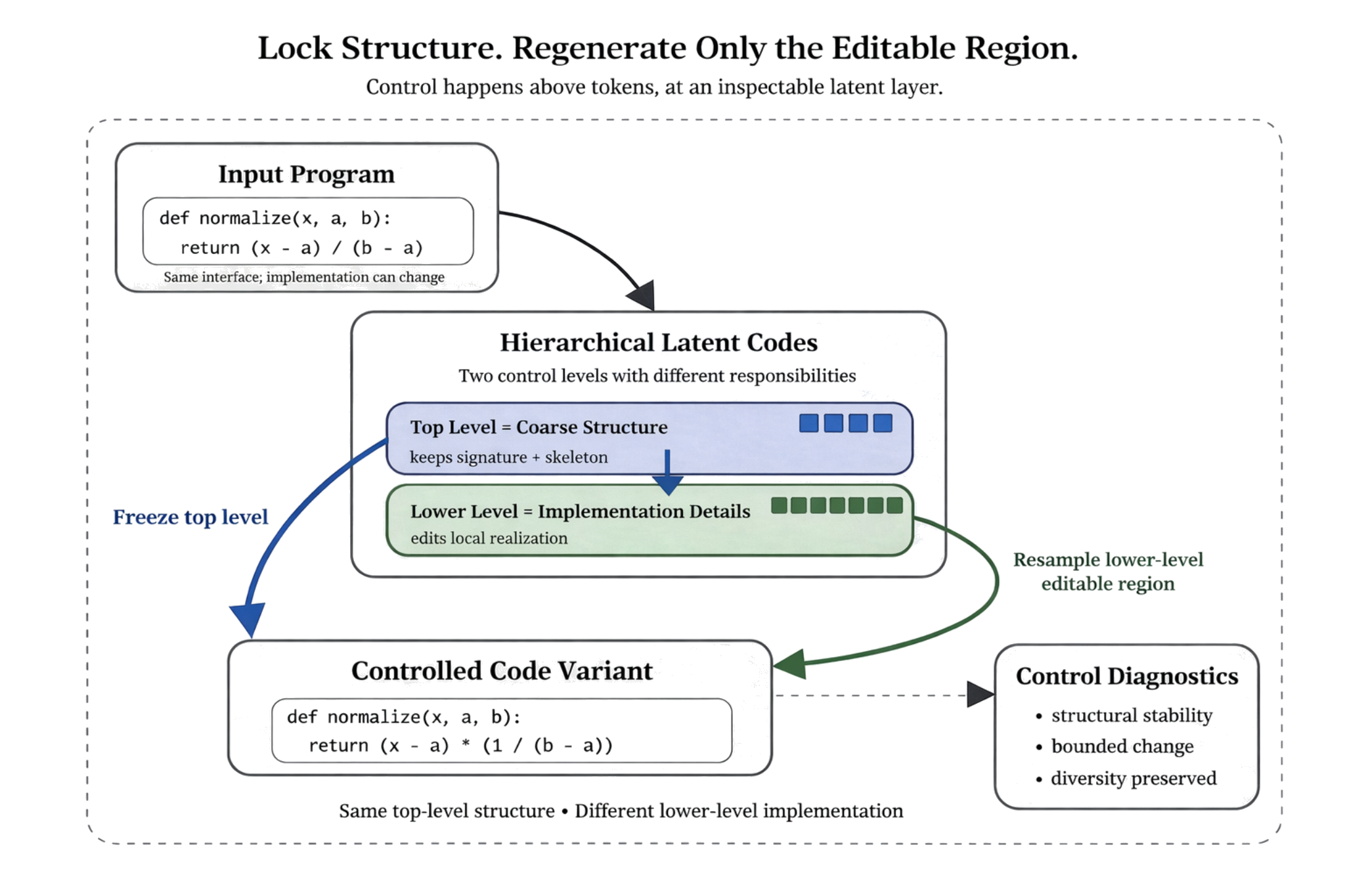}
  \caption{Encode to discrete codes, lock selected coarse positions, regenerate only editable positions, then inspect structural stability and scope of change.}
  \Description{A two-stage diagram showing a hierarchical codec, a masked generator over discrete codes, and software-engineering diagnostics such as structural control and error attribution.}
  \label{fig:overview}
\end{figure}

\section{Experimental Setting and Main Results}
We evaluate on 2,000 Python functions from a preprocessed CodeParrot Clean subset. All diagnostics use argmax decoding. \emph{Parse} is the fraction of outputs accepted by the Python parser; \emph{Skeleton} measures coarse program-form preservation; \emph{Signature} tracks the function-interface region; \emph{Unlocked change} is the fraction of editable positions that change; and \emph{Diversity} is sample uniqueness under repeated regeneration. Pipeline checks confirm exact recovery under full locking and perfect preservation of locked positions.

Table~\ref{tab:main} shows the main top-level result. Partial latent locking improves parse rate over unconditional generation while preserving non-trivial freedom in editable regions. Locking four prefix codes raises parse from 0.453 to 0.591; locking the latent span aligned to the function signature reaches 0.600. Unlocked change remains 0.936 and conditional diversity remains 0.998. Exact signature preservation stays low, which suggests that the earliest top-level codes capture coarse structural regularities more strongly than exact lexical interfaces.

\begin{table}[t]
\small
\centering
\caption{Top-level controlled regeneration. ``Sig.-span'' locks the code prefix covering the function-signature token span.}
\label{tab:main}
\begin{tabular}{@{}lccc@{}}
\toprule
\textbf{Setting} & \textbf{Parse} & \textbf{Skeleton} & \textbf{Signature} \\
\midrule
Codec reconstruction & 0.857 & 0.848 & 0.493 \\
Unconditional generation & 0.453 & 0.080 & 0.000 \\
Conditional, prefix $k{=}4$ & 0.591 & 0.295 & 0.061 \\
Conditional, sig.-span & 0.600 & 0.302 & 0.063 \\
\bottomrule
\end{tabular}
\end{table}

A prefix sweep shows a clean controllability--freedom trade-off. At $k{=}0$, the conditional model matches the unconditional baseline (parse 0.460; unlocked change 0.995). At $k{=}8$, parse rate rises to 0.675 while 86.7\% of unlocked positions still change. At $k{=}16$, the process reduces to codec reconstruction (parse 0.857; unlocked change 0.0). Lower-level diffusion under fixed top-level context is weaker but remains monotonic under locking, supporting a coarse-to-fine reading: the top level is the stronger structural control point, while the lower level supports bounded implementation refinement.

\begin{table}[t]
\small
\centering
\caption{Why operate above tokens?}
\label{tab:why}
\begin{tabular}{@{}lcc@{}}
\toprule
\textbf{Capability} & \textbf{Token-level} & \textbf{Latent control} \\
\midrule
Freeze coarse structure & limited & native \\
Partial regeneration & fragile & native \\
Inspectable control points & no & yes \\
Structured drift diagnosis & weak & direct \\
\bottomrule
\end{tabular}
\end{table}

\balance
\section{Implications and Limits}
The main implication is practical: hierarchical discrete latents can act as an inspectable control layer above tokens. They expose explicit control points that improve structural stability during regeneration while preserving freedom in editable regions, which is closer to bounded modification than to unconstrained code generation. This is the main benefit beyond parse rate alone: exact preservation of locked positions, bounded scope of change, and diagnostics that make the control surface inspectable.

The current evidence is intentionally narrow. We do not yet evaluate downstream correctness, refactoring utility, or optimized wall-clock latency; nor do we claim semantic equivalence. The present poster therefore establishes \emph{structural controllability} rather than full functional preservation. Future work should evaluate larger-scale settings and broader software-engineering tasks such as bounded repair and structure-preserving refactoring, while also assessing practical properties such as downstream correctness and latency.

\begin{acks}
This research is financially supported by the Foundation for National Technology Initiative's Projects Support as a part of the roadmap implementation for the development of the high-tech field of Artificial Intelligence for the period up to 2030 (agreement 70-2021-00187).
\end{acks}

\end{document}